\documentclass[aps,prd,twocolumn,nofootinbib,superscriptaddress]{revtex4-2}
\usepackage{amsmath,amssymb,graphicx,booktabs,xcolor}
\usepackage[colorlinks=true,linkcolor=blue,citecolor=blue,urlcolor=blue]{hyperref}
\usepackage[T1]{fontenc}
\usepackage{colortbl}   % \rowcolor-এর জন্য
\usepackage{bm}         % বোল্ড math শিরোনামের জন্য

\newcommand{\LCDM}{$\Lambda$CDM}
\newcommand{\rhode}{\rho_{\rm de}}
\usepackage{booktabs}
\usepackage{placeins}
\usepackage{xcolor}
\usepackage{hyperref}
\begin{document}

\title{Dynamical dark energy as a transient pulse: $\beta$CDM}

\author{Raj Kumar Das}
\email{raj1996cool@gmail.com}
\affiliation{Physics and Applied Mathematics Unit, Indian Statistical Institute, 203 B. T. Road, Kolkata 700108, India}

\begin{abstract}
We propose a one-parameter extension of the $\Lambda$CDM model in which the dark energy density evolves as $\rhode(z)/\rho_{\rm de,0}=1+\beta z\,e^{-\beta z}$, a transient pulse that arises as the critically damped solution of a relaxation equation for the deviation of the dark energy density from a cosmological constant. The model reduces exactly to \LCDM\ for $\beta=0$, satisfies $H(z=0)=H_0$ for every $\beta$, and for $\beta>0$ yields a dark energy equation of state that is quintessence-like today and crosses the phantom divide at $z_c=1/\beta$, where the dark energy density reaches a maximum of universal height $1+1/e$. We constrain the model with observational Hubble parameter measurements, baryon acoustic oscillation data from the Dark Energy Spectroscopic Instrument (DESI DR2), and Type Ia supernovae from Pantheon+, Union3 and DESY5 (Dovekie), both without and with a CMB distance prior. Without the CMB we find $\beta\simeq0.29$--$0.43$, with $\beta=0$ excluded at 95\% CL, $\Delta\chi^2\simeq-7.5$ to $-9.3$ and moderate Bayesian evidence for $\beta$CDM, $\Delta\ln Z\simeq-3.0$ to $-3.3$; including the CMB pulls $\beta$ towards zero and renders the evidence inconclusive.
\end{abstract}

\maketitle

%% ---------------------------------------------------------------------
\section{Introduction}
\label{sec:intro}
%% ---------------------------------------------------------------------
Dynamical dark energy has become one of the most actively studied aspects of late-time cosmology, and it has been explored extensively over the past decades. The idea of a varying cosmological term dates back to 1933, when Matvei Bronstein proposed a time-dependent cosmological constant, $\Lambda=\Lambda(t)$, whose monotonic decrease, a decaying vacuum in modern terms, would set an arrow of time and explain why the Universe expands rather than contracts~\cite{kragh2011}. Interest revived much later with the cosmological constant problem, namely the enormous mismatch between the observed value of $\Lambda$ and the vacuum energy expected from quantum field theory (QFT)~\cite{Weinberg:1988cp}. This motivated the proposal that the vacuum energy is carried by a slowly rolling scalar field~\cite{Wetterich:1987fm,Ratra:1987rm}, an idea that became central once observations of Type Ia supernovae revealed the accelerated expansion of the Universe~\cite{SupernovaSearchTeam:1998fmf,SupernovaCosmologyProject:1998vns}.

From a theoretical point of view, dynamical dark energy is commonly realised either through scalar fields, such as quintessence, phantom and k-essence~\cite{Caldwell:1997ii,Caldwell:1999ew,Chiba:1999ka,Zlatev:1998tr,Armendariz-Picon:2000nqq,Armendariz-Picon:2000ulo,Copeland:2006wr}, or through modified theories of gravity~\cite{Nojiri:2006ri,Nojiri:2017ncd,Clifton:2011jh,Bengochea:2008gz,DeFelice:2010aj,Cai:2015emx,Capozziello:2011et,Carroll:2003wy}. In parallel, a number of phenomenological parametrisations of the dark energy equation of state have been proposed and tested against observational data~\cite{Chevallier:2000qy,Linder:2002et,Jassal:2004ej,Barboza:2008rh,Feng:2012gf,Cooray:1999da,Efstathiou:1999tm}. Most notably, the latest baryon acoustic oscillation (BAO) measurements from the Dark Energy Spectroscopic Instrument (DESI), combined with CMB and Type Ia supernova data, show a preference for dynamical dark energy over a cosmological constant~\cite{DESI:2025zgx,DESI:2025fii,DESI:2025wyn}. In this work we propose a one-parameter dark energy model in which the deviation of the dark energy density from a cosmological constant behaves as a transient pulse, arising as the critically damped solution of a relaxation equation for this deviation. Following the usual nomenclature, we refer to it as $\beta$CDM, where $\beta$ is the single free parameter of the model.

The Letter is organised as follows. Section~\ref{sec:model} presents the model and its cosmological dynamics. Section~\ref{sec:results} describes the observational datasets and reports the results of our analysis, including the statistical comparison with $\Lambda$CDM. Section~\ref{sec:concl} summarises our conclusions.

%% ---------------------------------------------------------------------
\section{Dark energy model and background evolution}
\label{sec:model}
%% ---------------------------------------------------------------------
The consideration of a spatially flat Friedmann--Lema\^{i}tre--Robertson--Walker universe
in general relativity, $ds^2 = -dt^2 + a^2(t)\sum_i dx_i^2$ in comoving coordinates
$(t, x_i)$, leads to the standard $\Lambda$CDM scenario, expressed in terms of the
Hubble parameter $H = \dot{a}/a$ and the redshift $z=a^{-1}-1$ as
\begin{equation}
    H^2 = H_0^2 \left[ \Omega_{m0}(1+z)^3 + \left(1 - \Omega_{m0}\right) \right].
\end{equation}
Here $H_0$ and $\Omega_{m0}$ are the present values of the Hubble parameter and the matter
density parameter, respectively; radiation is neglected throughout, as it is negligible
at the late times probed here. Beyond the standard paradigm of cold dark matter (CDM) and a constant driver of cosmic acceleration, the cosmological constant with $\Omega_\Lambda=1-\Omega_{m0}$, a large body of work has explored a dynamical vacuum or, more generally, dynamical dark energy as a route to the outstanding cosmological problems. In this Letter we approach dynamical dark energy from a different angle. We first define the deviation parameter
\begin{equation}
    \delta_{\rm de}(z)=\frac{\rho_{\rm de}(z)}{\rho_{\rm de,0}}-1,
\end{equation}
where $\rho_{\rm de}(z)$ and $\rho_{\rm de,0}$ denote the physical dark energy density at redshift $z$ and at the present epoch ($z=0$), respectively. For a cosmological constant $\delta_{\rm de}(z)=0$ identically, whereas any dynamical dark energy gives $\delta_{\rm de}(z)\neq0$; $\delta_{\rm de}$ therefore quantifies the departure of the dark energy density from constancy. Differentiating the continuity equation $\dot\rho_{\rm de}+3H(1+w_{\rm de})\rho_{\rm de}=0$ once more with respect to redshift, we obtain the exact relation
\begin{equation}
    \delta''_{\rm de}(z)=U\big(w_{\rm de},w'_{\rm de},z\big)\,\big[1+\delta_{\rm de}(z)\big],
\label{eq:deviation}
\end{equation}
where
\begin{equation}
    U\big(w_{\rm de},w'_{\rm de},z\big)=\frac{3\big(1+w_{\rm de}\big)\big(2+3w_{\rm de}\big)}{(1+z)^2}+\frac{3w'_{\rm de}}{1+z},
\label{eq:U}
\end{equation}
and a prime denotes a derivative with respect to $z$. Equation~\eqref{eq:deviation} holds for any $w_{\rm de}(z)$. For $\Lambda$CDM, $w_{\rm de}=-1$ and $w'_{\rm de}=0$, so that $U=0$. For a constant equation of state $w_{\rm de}=w_0$, one finds $U(w_0,0,z)=m(m-1)/(1+z)^2$ with $m\equiv3(1+w_0)$, and Eq.~\eqref{eq:deviation} reduces to $\delta''_{\rm de}=m(m-1)(1+\delta_{\rm de})/(1+z)^2$. Its solution, $1+\delta_{\rm de}=(1+z)^m$, reproduces the familiar $w$CDM result $\rho_{\rm de}(z)=\rho_{\rm de,0}(1+z)^{3(1+w_0)}$. For redshift-dependent parametrisations such as CPL, JBP, FSLL or BA, $U$ takes a considerably more complicated form.

\begin{figure}[t]
  \centering
  \includegraphics[width=\columnwidth]{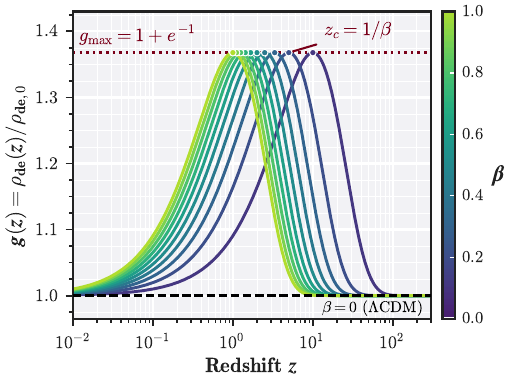}
  \caption{$g(z)=\rho_{\rm de}(z)/\rho_{\rm de,0}$ for $0\le\beta\le1$; dots mark the
  maximum $1+e^{-1}$ at $z_c=1/\beta$.}
  \label{fig:gz}
\end{figure}

Equation~\eqref{eq:deviation} nevertheless suggests a simple route to a one-parameter model with an evolving equation of state. We impose
$U=-\big(2\beta\,\delta'_{\rm de}+\beta^2\delta_{\rm de}\big)/\big(1+\delta_{\rm de}\big)$, where $\beta$ is a constant. Equation~\eqref{eq:deviation} then becomes
\begin{equation}
    \delta''_{\rm de}(z)+2\beta\,\delta'_{\rm de}(z)+\beta^2\delta_{\rm de}(z)=0,
\label{eq:damped}
\end{equation}
which describes a critically damped relaxation of $\delta_{\rm de}$, with redshift playing the role of time. Its general solution is $\delta_{\rm de}(z)=(A+Bz)\,e^{-\beta z}$. The normalisation $\delta_{\rm de}(0)=0$ gives $A=0$, while the continuity equation fixes $\delta'_{\rm de}(0)=3(1+w_0)=B$. Adopting the minimal one-parameter choice $B=\beta$, i.e.\ $w_0=-1+\beta/3$, we obtain $\delta_{\rm de}(z)=\beta z\,e^{-\beta z}$, and hence the dark energy density
\begin{equation}
    \rho_{\rm de}(z)=\rho_{\rm de,0}\left(1+\beta z\,e^{-\beta z}\right).
\label{eq:rho_de}
\end{equation}
The Hubble evolution then becomes
\begin{align}
E^2(z)\equiv\frac{H^2(z)}{H_0^2} &= \Omega_{m0}(1+z)^3+(1-\Omega_{m0})\,g(z), \label{eq:E2}\\
g(z) &= 1+\beta z\,e^{-\beta z}, \nonumber
\end{align}
so that $g(z)=\rho_{\rm de}(z)/\rho_{\rm de,0}$. Since $g(0)=1$, the normalisation $E(0)=1$
holds for every $\beta$. The deviation from the standard scenario is controlled by the
single parameter $\beta$, and $\beta=0$ recovers exactly the $\Lambda$CDM model. 
This behaviour is illustrated in Fig.~\ref{fig:gz}, which shows that the model approaches the $\Lambda$CDM limit, $g(z)\to1$, at high redshift, i.e.\ in the early Universe.
The
continuity equation $\dot\rho_{\rm de}+3H(1+w_{\rm de})\rho_{\rm de}=0$ then gives the
equation of state
\begin{align}
    w_{\rm de}(z) &= -1 + \frac{1+z}{3}\frac{d \ln g(z)}{dz} \nonumber\\
    &= -1+\frac{1+z}{3}\,\frac{\beta e^{-\beta z}(1-\beta z)}{1+\beta z e^{-\beta z}} .
    \label{eq:w}
\end{align}
Its present value is $w_{\rm de,0}=-1+\beta/3$, so for $\beta>0$ the dark energy is
quintessence-like ($w_{\rm de}>-1$) today. At $z=1/\beta$ the equation of state becomes
$w_{\rm de}(z=1/\beta)=-1$. To see this more clearly, we rewrite Eq.~\eqref{eq:w} as
$w_{\rm de}(z)=-1+\frac{1+z}{3}\,\phi(z)$, where
$\phi(z)=\frac{\beta e^{-\beta z}(1-\beta z)}{1+\beta z e^{-\beta z}}$.
For $\beta>0$, which ensures a positive dark energy density, and in the observable
region $z>0$, the dark energy is quintessence-like if $\phi(z)>0$ and phantom-like if
$\phi(z)<0$. Since $z>0$ and $\beta>0$ guarantee $\beta e^{-\beta z}>0$ and
$1+\beta z e^{-\beta z}>0$, the sign of $\phi(z)$ is fixed by the factor $(1-\beta z)$
alone. Hence, for $z<1/\beta$ we have $(1-\beta z)>0$ and the dark energy lies in the
quintessence regime, whereas for $z>1/\beta$ it lies in the phantom regime. The phantom
divide is therefore crossed at
\begin{equation}
    z_{c}= \frac{1}{\beta},
\end{equation}
where the dark energy density reaches its maximum,
$g_{\rm max}=g(z=1/\beta)= 1+ 1/e \simeq 1.37$ (Fig.~\ref{fig:gz}). At low redshift
($\beta z\ll 1$), where $e^{-\beta z}\simeq 1-\beta z$, the dark energy density grows
linearly with redshift, $g(z)\simeq 1+\beta z$. At very high redshift ($\beta z \gg 1$),
$e^{-\beta z}\to 0$ and $g(z)\to 1$, so the model asymptotically approaches the standard
$\Lambda$CDM behaviour.

Another notable feature is a future singularity in the equation of state parameter,
which is not shared by any physical quantity: the dark energy density, its pressure
and the Hubble parameter all remain finite there. It occurs where the dark energy
density vanishes, $1+\beta z e^{-\beta z}=0$, whose solution is
$z_s=-W_0(1)/\beta\simeq-0.567/\beta$, where $W_0$ is the principal branch of the
Lambert $W$ function. Since $\beta>0$, this point lies in the future, and it is
reached ($z_s>-1$) only for $\beta>W_0(1)\simeq0.567$. Such a divergence of $w_{\rm de}$
alone is a mild, barotropic-index (``$w$'') singularity~\cite{Dabrowski:2009kg}.

Using the definition $q=-1-\dot H/H^2$, the deceleration parameter becomes
\begingroup\small
\begin{equation}
q(z)=-1+\frac{3\Omega_{m0}(1+z)^3+(1-\Omega_{m0})\,\beta e^{-\beta z}(1+z)(1-\beta z)}
{2\left[\Omega_{m0}(1+z)^3+(1-\Omega_{m0})\left(1+\beta z e^{-\beta z}\right)\right]} .
\label{eq:q}
\end{equation}
\endgroup
Its present value is $q_0=q(z=0)=-1+\left[3\Omega_{m0}+\beta(1-\Omega_{m0})\right]/2$,
which reduces to the $\Lambda$CDM value for $\beta=0$. Splitting it as
$q_0=-1+\tfrac{3}{2}\Omega_{m0}+\tfrac{1}{2}\beta(1-\Omega_{m0})$, we can write
$q_{0,\beta}=q_{0,\Lambda{\rm CDM}}+\tfrac{1}{2}\beta(1-\Omega_{m0})$, where
$q_{0,\Lambda{\rm CDM}}=-1+\tfrac{3}{2}\Omega_{m0}\simeq-0.55$ for $\Omega_{m0}\simeq0.3$.
Since $\beta>0$ and $\Omega_{m0}<1$, the correction $\tfrac{1}{2}\beta(1-\Omega_{m0})$ is
positive, so for the same $\Omega_{m0}$ the model has a larger $q_0$ than $\Lambda$CDM.
As $q=-(\ddot a/a)/H^2$ with $H>0$, this means a weaker present-day acceleration.

%% ---------------------------------------------------------------------

\section{Observational constraints and model comparison}
\label{sec:results}

%% ---------------------------------------------------------------------
\paragraph*{Data and methodology.}
We use 62 measurements of $H(z)$, hereafter \textbf{OHD}, obtained from the differential
ages of passively evolving galaxies and from the radial BAO scale; details are given in
Refs.~\cite{Yang:2023qsz,Paul:2025wix}. For baryon acoustic oscillations (\textbf{BAO}),
we adopt the latest \textbf{DESI DR2} measurements~\cite{DESI:2025zgx} of $D_M/r_d$,
$D_H/r_d$ and $D_V/r_d$, where $D_M(z)$ is the comoving angular diameter distance,
$D_H(z)$ the Hubble distance and $D_V(z)$ the angle-averaged distance, all in units of
the comoving sound horizon at the drag epoch, $r_d$. We fix $r_d=147.09$~Mpc to the
Planck 2018 value~\cite{Planck:2018vyg}. For type Ia supernovae we use, one at a time,
three compilations: Pantheon+ (hereafter \textbf{Pan+})~\cite{Brout:2022vxf,Scolnic:2021amr}, the five-year Dark
Energy Survey sample with the Dovekie recalibration
(\textbf{DESY5}~\cite{DES:2024jxu,DES:2025sig}), and \textbf{Union3}~\cite{Rubin:2023jdq}.
% TODO: state how the SN magnitude offset is treated for each sample, e.g.
% "For Pan+ the absolute magnitude is varied as a nuisance parameter, while for
% DESY5 it is marginalized analytically" (+ Union3).
We further include the cosmic microwave background (\textbf{CMB}) through the shift
parameter $R=1.7502\pm0.0046$ at $z_*=1089.92$, a distance prior taken from
Ref.~\cite{Chen:2018dbv}. We sample $\{H_0,\Omega_{m0},\beta\}$ with flat priors
$H_0\in[50,100]$~km\,s$^{-1}$\,Mpc$^{-1}$, $\Omega_{m0}\in[0,1]$ and $\beta\in[0,1]$
using \textbf{EMCEE}~\cite{Foreman-Mackey:2012any}\footnote{\protect\href{https://github.com/dfm/emcee}{https://github.com/dfm/emcee}},
and analyse the chains with \textbf{GetDist}~\cite{Lewis:2019xzd}\footnote{\protect\href{https://github.com/cmbant/getdist}{https://github.com/cmbant/getdist}}.

% TODO: name the MCMC sampler (and convergence criterion) used for the chains.

\begin{figure*}[t]
  \centering
  \includegraphics[width=\textwidth]{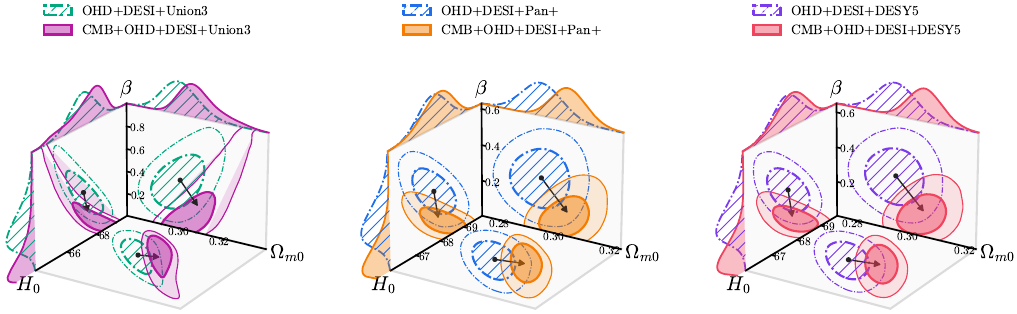}
  \caption{Marginalized 68\% and 95\% CL constraints on $(H_0,\Omega_{m0},\beta)$,
  projected on the three planes of each box, with the 1D posteriors drawn on
  the box edges. Left to right: Union3, Pan+ and DESY5, each combined with
  OHD+DESI DR2, without (hatched, dash-dot) and with (shaded, solid) the CMB
  shift parameter $R$. Arrows mark the shift of the posterior mean when $R$ is added.}
  \label{fig:beta_contours}
\end{figure*}

\begin{table*}[t]
\centering
\begin{ruledtabular}
\begin{tabular}{lccc}
Data & $H_0$ & $\Omega_{m0}$ & $\beta$ \\
\hline
OHD+DESI+Union3      & $67.18\pm 0.81\,(^{+1.54}_{-1.60})$ & $0.2978^{+0.0079}_{-0.0095}\,(^{+0.0184}_{-0.0162})$ & $0.430^{+0.139}_{-0.204}\,(^{+0.368}_{-0.331})$ \\
OHD+DESI+Pan+        & $67.77\pm 0.58\,(\pm 1.15)$          & $0.2934\pm 0.0071\,(^{+0.0143}_{-0.0138})$          & $0.292^{+0.100}_{-0.117}\,(^{+0.227}_{-0.205})$ \\
OHD+DESI+DESY5       & $67.69\pm 0.55\,(^{+1.07}_{-1.08})$ & $0.2936\pm 0.0069\,(^{+0.0138}_{-0.0134})$          & $0.311^{+0.098}_{-0.114}\,(^{+0.225}_{-0.200})$ \\
\hline
CMB+OHD+DESI+Union3  & $67.45^{+1.36}_{-0.62}\,(^{+1.69}_{-2.30})$ & $0.3067^{+0.0064}_{-0.0110}\,(^{+0.0200}_{-0.0164})$ & $<0.26\,(<0.73)$ \\
CMB+OHD+DESI+Pan+    & $67.94^{+0.68}_{-0.53}\,(^{+1.14}_{-1.21})$ & $0.3030\pm 0.0061\,(^{+0.0124}_{-0.0116})$          & $0.130^{+0.042}_{-0.114}\,(^{+0.164}_{-0.130})$ \\
CMB+OHD+DESI+DESY5   & $67.84^{+0.64}_{-0.53}\,(^{+1.07}_{-1.20})$ & $0.3037\pm 0.0058\,(^{+0.0118}_{-0.0112})$          & $0.143^{+0.054}_{-0.108}\,(^{+0.160}_{-0.143})$ \\
\end{tabular}
\end{ruledtabular}
\caption{Mean values with 68\% CL errors and, in brackets, 95\% CL errors on the $\beta$CDM parameters ($H_0$ in km\,s$^{-1}$\,Mpc$^{-1}$). For CMB+OHD+DESI+Union3 the 68\% (95\%) CL upper limits on $\beta$ are given.}
\label{tab:params}
\end{table*}
\paragraph*{Observational constraints.}
We confront the model with two classes of data combinations, OHD+DESI+SNe~Ia and
CMB+OHD+DESI+SNe~Ia, for each of the three SN samples (Table~\ref{tab:params}).
For the OHD+DESI+SNe~Ia combinations the matter density lies in the range
$\Omega_{m0}\simeq0.2934$--$0.2978$, while the inclusion of the CMB shifts it
slightly upwards to $0.3030$--$0.3067$, closer to the Planck $\Lambda$CDM
value~\cite{Planck:2018vyg}. In both cases the Union3 combinations yield the largest
$\Omega_{m0}$ and the lowest $H_0$, consistent with the $H_0$--$\Omega_{m0}$
anti-correlation visible in Fig.~\ref{fig:beta_contours}. The Hubble constant remains
close to the Planck determination, $H_0\simeq67.2$--$67.9$~km\,s$^{-1}$\,Mpc$^{-1}$,
so the model does not alleviate the $H_0$ tension.

The key quantity is the single extra degree of freedom, $\beta$. Without the CMB,
all three combinations yield a non-zero value, $\beta\simeq0.292$--$0.430$, and the
$\Lambda$CDM limit $\beta=0$ lies outside the 95\% CL interval in each case. These
values imply $w_{\rm de,0}=-1+\beta/3\simeq-0.90$ to $-0.86$ and a phantom crossing at
$z_c=1/\beta\simeq2.3$--$3.5$. Adding the CMB pulls $\beta$ towards zero
($\beta=0.130^{+0.042}_{-0.114}$ for Pan+ and $0.143^{+0.054}_{-0.108}$ for
DESY5, both compatible with $\beta=0$ at 95\% CL), and, through the
$\beta$--$\Omega_{m0}$ anti-correlation, raises $\Omega_{m0}$, as indicated by the
arrows in Fig.~\ref{fig:beta_contours}. For CMB+OHD+DESI+Union3 the posterior of
$\beta$ peaks close to the prior boundary, and only upper limits are obtained,
$\beta<0.26$ ($<0.73$) at 68\% (95\%) CL.

\begin{figure*}[t]
  \centering
  \includegraphics[width=\textwidth]{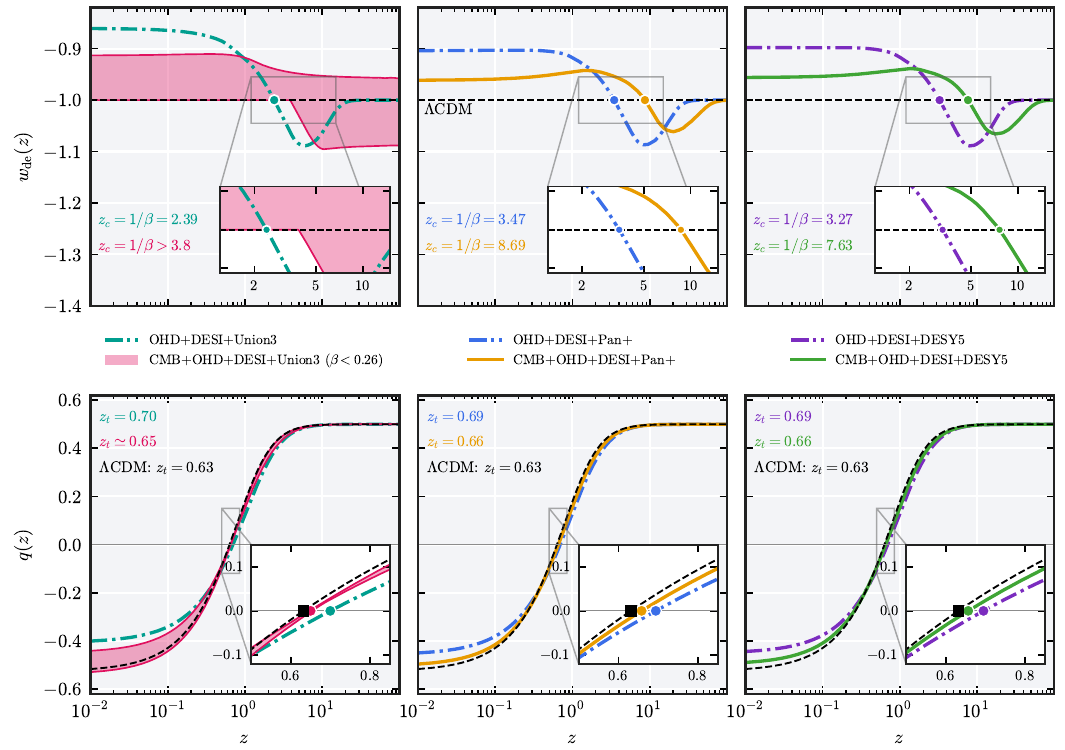}
  \caption{Reconstructed $w_{\rm de}(z)$ (top) and $q(z)$ (bottom) for all dataset
  combinations; black lines show $\Lambda$CDM. Insets zoom on $z_c$ and $z_t$.}
  \label{fig:wq}
\end{figure*}

We now examine the cosmological evolution implied by the observational constraints.
Figure~\ref{fig:wq} shows the deceleration parameter $q(z)$ and the dark-energy
equation of state $w_{\rm de}(z)$, highlighting the phantom-crossing redshift $z_c$
and the deceleration--acceleration transition redshift $z_t$, and compares them with
the standard $\Lambda$CDM scenario based on the Planck fiducial
values~\cite{Planck:2018vyg}. Without the CMB, our model enters the accelerating
phase somewhat earlier than $\Lambda$CDM ($z_t\simeq0.69$--$0.70$ vs.\ $0.63$),
whereas the inclusion of the CMB brings the transition point closer to the
standard-model value ($z_t\simeq0.65$). Since $w_{\rm de}(z)$ depends only on the
model parameter $\beta$, for CMB+OHD+DESI+Union3, where $\beta$ is not fully
constrained, we obtain a band of $w_{\rm de}(z)$ instead of a single curve. The
crossing redshifts in the CMB-added cases are also higher than those without the
CMB ($z_c\simeq2.3$--$3.5$ without and $z_c\simeq7.0$--$9.0$ with the CMB), i.e.\
the CMB shifts the phantom crossing of the $\beta$CDM model to earlier cosmic times.
The most interesting feature is that the phantom phase is not permanent: at high
redshift the $\beta$CDM model returns to the $\Lambda$CDM regime.

\begin{figure*}[t]
  \centering
  \includegraphics[width=\textwidth]{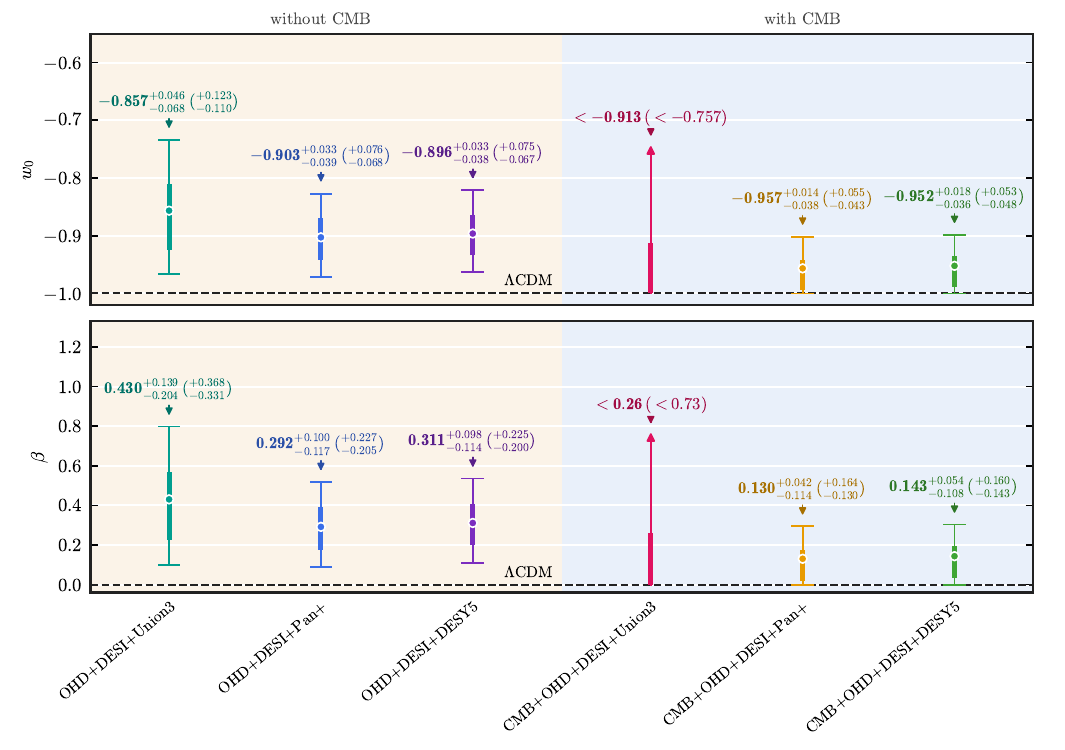}
  \caption{68\% and 95\% CL constraints on $w_{\rm de,0}$ (top) and $\beta$ (bottom).}
  \label{fig:whisker}
\end{figure*}

Adding the CMB therefore drives the $\beta$CDM model towards $\Lambda$CDM: as seen in
Fig.~\ref{fig:beta_contours}, the $\beta$ contours shift towards $\beta=0$ once the
CMB is included. This is shown more clearly in Fig.~\ref{fig:whisker}.

Since $w_{\rm de,0}=-1+\beta/3$ and $\beta>0$, the present-day equation of state
lies in the quintessence regime for all combinations. Without the CMB,
$w_{\rm de,0}\simeq-0.90$ ($-0.86$ for Union3) and the $\Lambda$CDM value
$w_{\rm de,0}=-1$ is excluded at 95\% CL, whereas with the CMB,
$w_{\rm de,0}\simeq-0.95$ and the 95\% CL intervals of both $\beta$ and
$w_{\rm de,0}$ reach the $\Lambda$CDM boundary ($\beta=0$, $w_{\rm de,0}=-1$).

\begin{table}[t]
\centering
\footnotesize
\renewcommand{\arraystretch}{1.2}
\setlength{\tabcolsep}{4pt}
\begin{tabular}{l cc cc c}
\toprule
 & \multicolumn{2}{c}{$\ln\mathcal{L}_{\rm max}$} & \multicolumn{2}{c}{$\ln Z$} & \\
\cmidrule(lr){2-3}\cmidrule(lr){4-5}
SNe\,Ia & $\beta$CDM & $\Lambda$CDM & $\beta$CDM & $\Lambda$CDM & $\Delta\ln Z$ \\
\midrule
\multicolumn{6}{c}{\textcolor{blue!55!black}{\textbf{OHD+DESI+SNe\,Ia} (moderate)}} \\
\cmidrule(lr){1-6}
Pan+   & $-726.59$ & $-730.34$ & $-741.22$ & $-744.24$ & $\mathbf{-3.02}$ \\
DESY5  & $-840.56$ & $-845.21$ & $-850.74$ & $-854.07$ & $\mathbf{-3.33}$ \\
Union3 & $-38.44$  & $-42.32$  & $-47.98$  & $-50.95$  & $\mathbf{-2.97}$ \\
\midrule
\multicolumn{6}{c}{\textcolor{red!60!black}{\textbf{CMB+OHD+DESI+SNe\,Ia} (inconclusive)}} \\
\cmidrule(lr){1-6}
Pan+   & $-729.76$ & $-730.45$ & $-744.98$ & $-744.16$ & $\mathbf{0.82}$ \\
DESY5  & $-844.05$ & $-845.24$ & $-854.76$ & $-854.24$ & $\mathbf{0.53}$ \\
Union3 & $-42.19$  & $-42.53$  & $-52.47$  & $-51.59$  & $\mathbf{0.87}$ \\
\bottomrule
\end{tabular}
\caption{Maximum log-likelihood and Bayesian evidence of $\beta$CDM and $\Lambda$CDM,
with $\Delta\ln Z=\ln Z_{\Lambda{\rm CDM}}-\ln Z_{\beta{\rm CDM}}$; positive values
favour $\Lambda$CDM. Evidence levels follow the modified Jeffreys
scale~\cite{Trotta:2008qt}.}
\label{tab:evidence}
\end{table}

\paragraph*{Evidence and goodness of fit.}
We compare $\beta$CDM with $\Lambda$CDM through the Bayesian evidence, computed with
the nested sampler \textbf{{DYNESTY}}\footnote{\protect\url{https://github.com/joshspeagle/dynesty}}~\cite{Speagle:2019ivv}.
The Bayes factor is
\begin{equation}
B_{ij}=\frac{p(x|\mathcal{M}_i)}{p(x|\mathcal{M}_j)}=\frac{Z_i}{Z_j},\qquad
\ln B_{ij}\equiv\Delta\ln Z=\ln Z_i-\ln Z_j ,
\label{eq:bayes_factor}
\end{equation}
where $\mathcal{M}_i$ is the reference model ($\Lambda$CDM) and $\mathcal{M}_j$ is the model under
consideration ($\beta$CDM), so that
$\Delta\ln Z=\ln Z_{\Lambda\rm CDM}-\ln Z_{\beta\rm CDM}$ and negative values favour
$\beta$CDM. Following the modified Jeffreys scale~\cite{Trotta:2008qt}, we interpret
$|\Delta\ln Z|<1$, $1$--$2.5$, $2.5$--$5$ and $>5$ as inconclusive, weak, moderate
and strong evidence, respectively. The values are listed in Table~\ref{tab:evidence};
the $\Lambda$CDM evidences without the CMB are taken from the background-only analysis of Ref.~\cite{Das:2026hof},
obtained with identical data and priors.

Without the CMB, $\beta$CDM improves the fit by $\Delta\chi^2\simeq-7.5$ to $-9.3$
and is moderately favoured over $\Lambda$CDM, with $|\Delta\ln Z|\simeq2.97$--$3.33$
consistently for all three SNe~Ia samples. When the CMB is included, $\beta$ is
pulled from the non-zero region towards zero, and the improvement in fit shrinks to
$\Delta\chi^2\simeq-0.7$ to $-2.4$, which no longer compensates the Occam penalty
of the extra parameter. The evidence for $\beta$CDM therefore drops to the
inconclusive region, $\Delta\ln Z\simeq0.53$--$0.87$.

\begin{figure}[!htbp]
  \centering  \includegraphics[width=0.9\columnwidth]{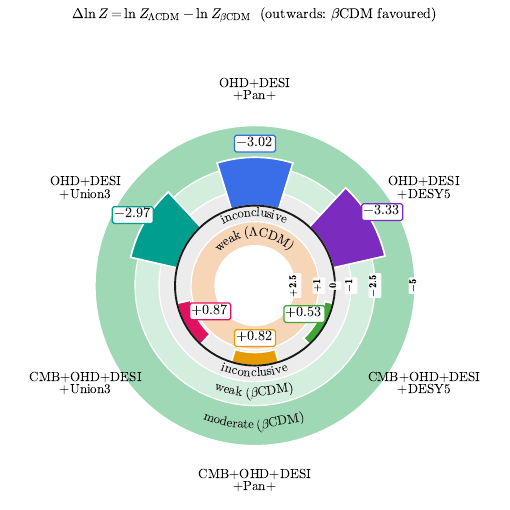}
  \caption{$\Delta\ln Z$ for all combinations; outward bars favour $\beta$CDM.
  Rings: modified Jeffreys scale~\cite{Trotta:2008qt}.}
  \label{fig:evidence}
\end{figure}

This behaviour is visualized
in Fig.~\ref{fig:evidence}.

%% ---------------------------------------------------------------------
\section{Conclusions}
\label{sec:concl}
%% ---------------------------------------------------------------------
We have proposed a one-parameter dark energy model, Eq.~\eqref{eq:E2}, obtained as the critically damped solution of a linear relaxation equation for the deviation $\delta_{\rm de}$ of the dark energy density from a cosmological constant. In this model a single parameter, $\beta$, simultaneously fixes the present value of the equation of state, $w_{\rm de,0}=-1+\beta/3$, the redshift of the phantom crossing, $z_c=1/\beta$, and the position of the maximum of the dark energy density, whose height, $g_{\max}=1+1/e$, is universal and independent of $\beta$.

The most notable feature of the model is that the entire evolution of the equation of state is controlled by $\beta$ alone. In particular, the model does not enter a permanent phantom regime: $w_{\rm de}(z)$ drops below $-1$ only within a finite redshift interval beyond $z_c$, reaches a minimum and then relaxes back to $-1$ at high redshift. The location and depth of this minimum depend only on $\beta$, $w_{\min}=w_{\min}(\beta)$; the conditions $dw_{\rm de}/dz=0$ and $d^2w_{\rm de}/dz^2>0$ lead to a transcendental equation, so the minimum can only be located numerically, as illustrated in Fig.~\ref{fig:wq}.

For the background data combinations OHD+DESI DR2+SNe\,Ia, the model consistently prefers a non-zero deviation, $\beta\neq0$, from $\Lambda$CDM and improves the fit, with $\Delta\chi^2=-7.50$, $-9.30$ and $-7.76$ for Pan+, DESY5 and Union3, respectively, and the Bayesian evidence moderately favours $\beta$CDM, with $\Delta\ln Z=-3.02$, $-3.33$ and $-2.97$. When the CMB shift parameter is included, the posterior of $\beta$ is pulled towards $\beta=0$, and correspondingly the equation of state, including its present value $w_{\rm de,0}$, is driven towards $w_{\rm de}=-1$, as seen in Fig.~\ref{fig:whisker}. The improvement in fit is then reduced to $\Delta\chi^2=-1.38$, $-2.38$ and $-0.68$, which no longer compensates for the Occam penalty associated with the additional parameter~\cite{Trotta:2008qt}. As a result, the evidence for the CMB combinations becomes inconclusive, with $\Delta\ln Z=0.82$, $0.53$ and $0.87$ (Fig.~\ref{fig:evidence}).

The $\beta$CDM model thus provides a one-parameter dynamical dark energy scenario that accounts for the late-time cosmic acceleration and the background cosmographic behaviour, but it also has limitations. The most important one is that the phantom crossing occurs at $z_c=1/\beta>1$ for the prior range considered, i.e.\ considerably earlier than the low-redshift crossing, $z\sim0.4$--$0.5$, suggested by several reconstructions of the equation of state. Since dark energy contributes only a small fraction of the total density at these redshifts, the phantom phase is a prediction of the model rather than a feature directly constrained by current data. Moreover, a single parameter rigidly links $w_{\rm de,0}$, $z_c$ and the depth of the phantom minimum. As for any model crossing $w=-1$, the phantom phase cannot be realised by a single minimally coupled scalar field and requires a more general theoretical framework. Finally, the present analysis is restricted to the background level. In future work the model should be tested at the level of linear perturbations, against the full CMB power spectra rather than the shift parameter alone, and with growth-of-structure data.

Overall, we have presented $\beta$CDM as an alternative dynamical dark energy model with the minimal number of additional degrees of freedom, which reduces to the standard $\Lambda$CDM paradigm in the limit $\beta\to0$ and, for any $\beta$, at sufficiently high redshift.

\begin{acknowledgments}
I am grateful to my supervisor, Prof. Subir Ghosh, and my joint supervisor, Dr. Supriya Pan, for their constant motivation and support throughout this work. I am also deeply thankful to my parents, Phani Bhusan Das and Beauty Das, for their continuous encouragement of my research. I would like to thank my academic brother, Surajit Das, and Rahul Shah for helpful discussions. The author acknowledges the use of Claude (Opus 5.5; Anthropic) as an AI-assisted tool during the preparation of this manuscript, including for language editing, literature searches, and  assistance with improving the figures. All scientific content, analyses, and conclusions were directed and independently verified by the author.
\end{acknowledgments}
%% TODO: move to a .bib file if preferred; keys follow INSPIRE where known.

% \bibliography{...} লাইনের ঠিক আগে

\FloatBarrier
\bibliography{beta}

\end{document}